\documentclass[sigconf, screen, nonacm]{acmart}

\renewcommand\footnotetextcopyrightpermission[1]{}

\setcopyright{none}

\usepackage{amsmath,amssymb,amsfonts}
\usepackage{array, adjustbox}
\usepackage[caption=false,font=normalsize,labelfont=sf,textfont=sf]{subfig}
\usepackage{textcomp}
\usepackage{stfloats}
\usepackage{url}
\usepackage{verbatim}
\usepackage{graphicx}
\usepackage{tikz}
\usepackage{xcolor}
\usepackage[scaled]{helvet} 

\definecolor{mygreen}{HTML}{003300}
\definecolor{myblue}{HTML}{000033}

\usepackage{multirow}
\usepackage{booktabs}
\usepackage{tabularx}
\usepackage{ragged2e}
\usepackage{makecell}

\newcommand*\customcircled[2][mygreen]{%
  \tikz[baseline=(char.base)]{
    \node[
      shape=circle, 
      fill=#1, 
      text=white, 
      inner sep=0.5pt, 
      minimum size=1.1em,
      font=\fontfamily{phv}\selectfont\bfseries\small
    ] (char) {#2};
  }%
}

\newcommand*\greencircled[1]{\customcircled[mygreen]{#1}}
\newcommand*\bluecircled[1]{\customcircled[myblue]{#1}}

\newcolumntype{L}[1]{>{\RaggedRight\arraybackslash}p{#1}}
\newcolumntype{C}[1]{>{\Centering\arraybackslash}p{#1}}
\newcolumntype{Y}{>{\RaggedRight\arraybackslash}X}

\usepackage{enumitem}

\author{
Mohammed Nabeel$^{\ast\dagger}$, Akashdeep Saha$^{\ast\dagger}$, Armin Darjani$^{\ddagger}$, Buddhi Perera$^{\S}$, Akash Kumar$^{\ddagger}$, \\Michail Maniatakos$^{\dagger}$, Ramesh Karri$^{\S}$, Ozgur Sinanoglu$^{\dagger}$, Paul Gratz$^{\P}$, Johann Knechtel$^{\dagger}$
}

\affiliation{%
  \institution{$^{\ddagger}$NYU Tandon School of Engineering, New York, USA \quad $^{\dagger}$NYU Abu Dhabi, Abu Dhabi, UAE,
  \\ \quad $^{\S}$Ruhr University Bochum, Bochum, Germany, \quad $^{\P}$Texas A\&M University, Texas, USA}
  \country{} 
}
\email{\{mtn2, as19360\}@nyu.edu, armin.darjani@ruhr-uni-bochum.de, ghp7482@nyu.edu, akash.kumar@ruhr-uni-bochum.de, \{michail.maniatakos, rkarri, os22\}@nyu.edu, pgratz@tamu.edu, johann@nyu.edu}

\thanks{$^{\ast}$Both authors contributed equally to this research.}

\renewcommand{\shortauthors}{Mohammed Nabeel et al.}


\begin{document}

\title{No Lease, No Function: ECC-Embedded Hardware Runtime Authorization for Shared IPs}

\begin{abstract}
Chiplet-based and multi-tenant systems share accelerators and other hardware IP blocks among mutually distrustful software contexts. Today, access to a shared IP is policed upstream, by an IOMMU or interconnect firewall. If that check is misconfigured or bypassed, the request reaches a fully functional IP and is served like any other.

We propose \emph{functional leasing}: the IP itself stays locked, and it performs its intended function only for a request that carries a valid, time-limited lease for that caller. We build on logic locking, turning it from a one-time activation step at manufacturing into a check made on every request. A root of trust issues each lease as a public credential encoded in a single error-correcting-code word, which carries both the key that unlocks the IP and the proof of who may use it. A small wrapper at the IP verifies the credential against a caller ID attached by trusted hardware and keeps no per-lease state; revoking a lease simply means not renewing it.

Our prototype protects an AES accelerator in a Linux RISC-V SoC. A Linux application waits 31.9--32.6~$\mu$s for one encryption request on the unprotected accelerator; the lease check adds an expected 1.01~$\mu$s ($\approx 3.1\%$) to that turnaround time. In a 7~nm process, the credential decoder occupies 0.0085~mm$^2$ and the complete wrapper occupies 0.0133~mm$^2$.

 \end{abstract}

\maketitle

\section{Introduction}

Modern computing platforms no longer have fixed trust boundaries. Multi-vendor chiplet integration combines compute, memory, and accelerator dies from different suppliers onto a shared interposer~\cite{nabeel20202}, while cloud and edge platforms dynamically share high-value accelerators (e.g., NPUs, cryptographic engines) across mutually distrustful tenants~\cite{piccolboni2022accelerators,shen2024tedge}. Moreover, export controls and pay-per-use licensing motivate protecting specialized IP blocks even when an adversary controls the host OS, hypervisor, or third-party chiplets on the fabric. Consequently, hardware must continuously enforce a dynamic policy: \emph{which execution context may use a specific IP block right now, and for how long?}

\begin{figure*}[!t]
    \centering
    \includegraphics[width=1.0\textwidth]{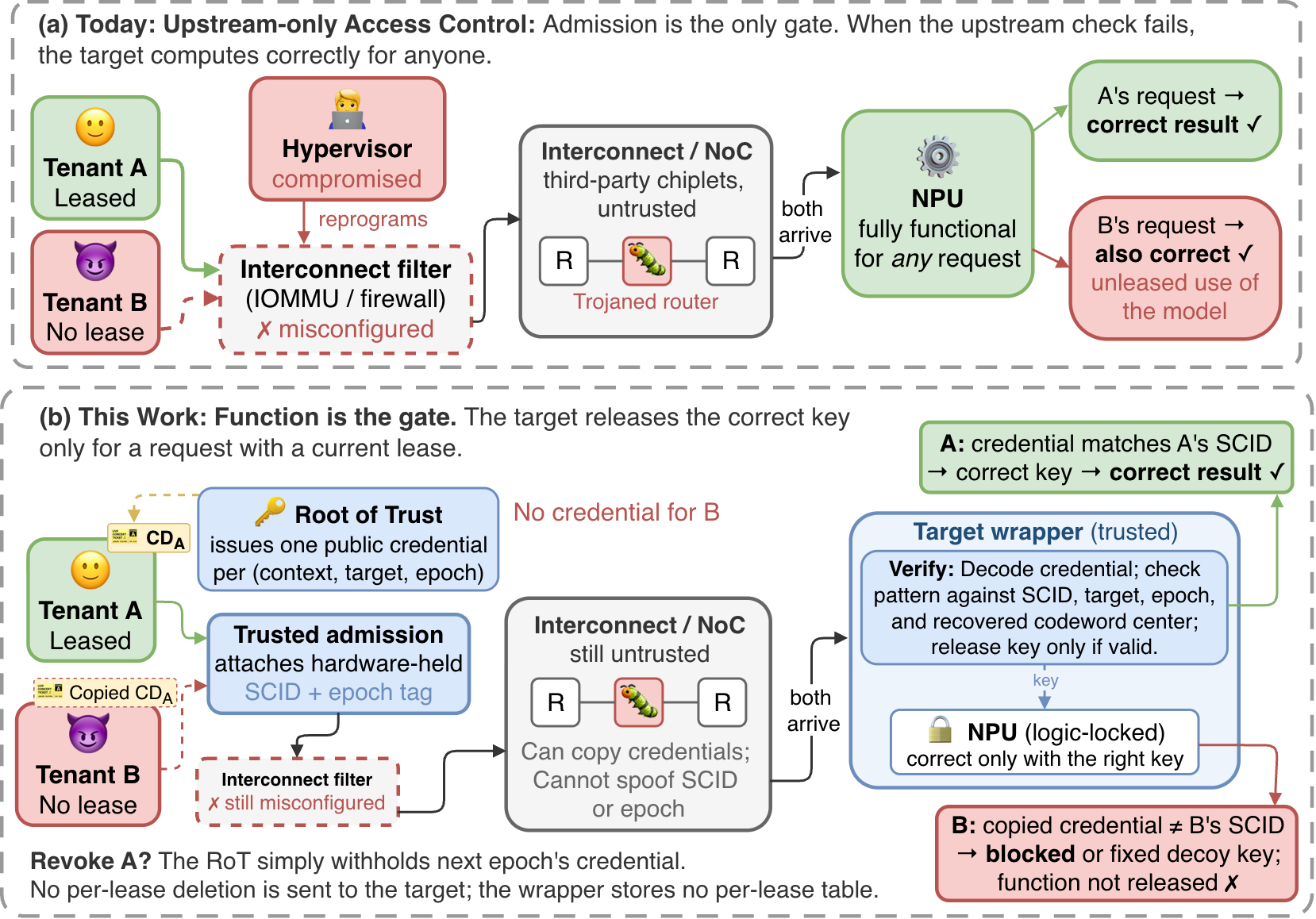} 
    \caption{Overview of functional leasing. \textbf{(a)} Under upstream-only access control, a misconfigured firewall or untrusted fabric lets an unauthorized context use a functional accelerator. \textbf{(b)} Under functional leasing, the wrapper releases the functional key only if the credential matches the hardware-tagged SCID, epoch, target ID, and decoded center; otherwise it blocks the request or applies a fixed decoy key.
    }
    \label{fig:motivation}
    \vspace{-3mm}
\end{figure*}

Existing architectures enforce access control primarily by filtering whether a request can \emph{reach} a target IP. Initiator-side wrappers, IOMMUs, and interconnect firewalls check permissions upstream, assuming the target IP itself can remain permanently unlocked. Figure~\ref{fig:motivation}(a) shows what happens when that assumption fails. Reading left to right, two tenants share an NPU behind an upstream filter and an untrusted interconnect: Tenant~A holds a lease, whereas Tenant~B does not. A compromised hypervisor reprograms the filter, letting both requests reach the NPU. Because nothing downstream checks again and the NPU is permanently unlocked, both tenants receive a correct result, allowing Tenant~B to use the accelerator without a lease. Upstream checks can also be bypassed via protocol flaws (such as PCIe address-translation spoofing~\cite{markettos2019thunderclap}) or subverted by a malicious chiplet, causing theft of compute or breaking hardware entitlement.

Placing a monitor at the target IP mitigates upstream bypasses~\cite{piccolboni2022accelerators,restuccia2025bastion}, but traditional target-side monitors face two limitations: First, they leave the IP unlocked behind a simple pass/block switch rather than binding permission to the circuit's functionality. Second, storing per-context Access Control Lists (ACLs) at every target scales poorly as contexts and dynamic leases grow. Conversely, hardware functional locking (e.g., logic locking~\cite{roy2008epic,saha2025midas}) ties circuit behavior to a secret key, but operates as a one-time chip-activation step rather than a fine-grained runtime control.

To bridge this gap, we introduce \emph{functional leasing} (Figure~\ref{fig:motivation}(b)), keeping each shared IP functionally locked at runtime and requiring every request to carry a cryptographic \emph{lease credential} that unlocks the IP for that operation. In Figure~\ref{fig:motivation}(b), the upstream filter is still misconfigured and both requests still arrive at the target, but the NPU is now functionally locked behind a trusted wrapper. At the top left, the Root of Trust (RoT) issues a credential $CD_A$ to Tenant~A and none to Tenant~B. Below it, trusted admission hardware stamps every outgoing request with the sender's unforgeable Security Context ID (SCID) and current epoch. Tenant~A's credential matches its stamped SCID, so the wrapper releases the key and A gets a correct result. Tenant~B can only copy $CD_A$ from memory, which fails against B's stamped SCID; the wrapper blocks the request or runs the NPU under a fixed, isolated decoy key while metering failed guesses in hardware.

The credential therefore has two jobs: delivering the masked key that unlocks the IP, and proving that this caller holds a current lease—while residing in untrusted memory and traversing a noisy, untrusted fabric, without a per-lease table at the wrapper. A wrapped key with an appended cryptographic tag handles incidental bit flips poorly: a single flipped bit makes an honest request look like a forgery, consuming the hardware failure budget. An Error-Correcting Code (ECC) is a natural fit because an ECC word has two separable parts: a codeword center that survives bit errors, and the error pattern itself, which the decoder recovers for free. For each lease, the RoT places the target's masked key at the ECC codeword center and intentionally flips selected bits using a Pseudorandom Function (PRF) over the SCID, target, epoch, and center. At runtime, the wrapper decodes the center despite intentional flips and bounded channel noise, verifies that the observed bit-error displacement matches the expected PRF pattern, and only then unmasks the functional key.

Because the lease proof travels with the request, the wrapper stores \textit{no per-context or per-lease tables}—only two fixed-size register banks for hitless epoch transitions. To revoke a lease, the RoT simply withholds the next epoch's credential while in-flight requests drain under the retiring bank.

Our main contributions are:
\begin{itemize}[leftmargin=*,nosep]
  \item \textbf{Runtime Functional Leasing:} We repurpose hardware locking into a dynamic, per-context runtime authorization mechanism that survives upstream filter bypasses.
  \item \textbf{Table-Free Wrapper and Hitless Renewal:} We design a target wrapper with constant $O(1)$ state—just two fixed-size epoch banks—paired with an in-flight drain protocol for seamless lease renewal and revocation.
  \item \textbf{ECC-Embedded Lease Credentials:} To our knowledge, we are the first to use the correctable error pattern of an ECC word as a hardware authorization credential, simultaneously transporting a masked functional key and context-bound lease proof with formal bounds against online forgery and payload substitution.
  \item \textbf{Implementation and Evaluation:} We instantiate functional leasing with a Reed--Muller $\mathrm{RM}(3,9)$ code and evaluate a reference model, a 100~MHz LiteX/VexRiscv-SMP prototype, and RTL synthesis. $\mathrm{RM}(3,9)$ decoding takes 4~cycles and the full lease check takes 101~cycles, adding an expected $\approx 3.1\%$ ($1.01~\mu$s) to a Linux application's 31.9--32.6~$\mu$s AES turnaround time. Batched renewals cut staging traffic by up to 41.4\%, and in ASAP7 7~nm at 1~GHz the decoder occupies 0.0085~mm$^2$ (0.0133~mm$^2$ for the complete wrapper).
\end{itemize}


\section{Motivation and Background}
\label{sec:motivation}


Securing shared hardware IPs requires answering two critical questions: \textit{who} is allowed to invoke an IP, and \textit{what happens} when an upstream access check is bypassed. Three modern trends make this problem acute:
\begin{enumerate}[leftmargin=*,nosep]
\item \textit{Multi-vendor chiplet integration} places third-party dies and interconnects inside the package, exposing die-to-die links to snooping, spoofing, or packet injection~\cite{nabeel20202,salem2021trustworthy}.
\item \textit{Fine-grained accelerator sharing} multiplexes mutually distrustful tenants across high-value NPUs and cryptographic engines, requiring permissions that change dynamically at runtime~\cite{piccolboni2022accelerators,shen2024tedge}.
\item \textit{Hardware licensing and export controls} on advanced compute dies~\cite{haque2025noxlock} create scenarios where an adversary has full administrative control over the host software and board, seeking to use locked or unlicensed IP capabilities without authorization.
\end{enumerate}

\subsection{Why Upstream Access Control Fails}
\label{sec:bypass}

Most SoC access-control mechanisms enforce permissions upstream--at the initiating core, DMA engine, or interconnect firewall. If an attacker bypasses these filters, the target IP processes the unauthorized request normally because the IP itself is permanently unlocked.

For example, the \textit{Thunderclap} vulnerability showed that an IOMMU can be bypassed when a malicious peripheral asserts PCIe ``pre-translated'' Address Translation Services (ATS) bits, causing the host to skip address translation and permission checks~\cite{markettos2019thunderclap}. Similarly, in a multi-chiplet system, a compromised hypervisor or malicious chiplet can misconfigure programmable NoC firewall rules or inject unauthorized requests onto the fabric, as illustrated in Figure~\ref{fig:motivation}(a).

\subsection{Prior Work and Architectural Gap}
\label{sec:related}

Table~\ref{tab:functional-authorization-comparison} compares prior work across five categories:

\paragraph{Interconnect and Target-Side Firewalls.} Initiator-side wrappers (AKER~\cite{restuccia2021aker,restuccia2023framework}), RoT-configured NoC sockets (BASTION~\cite{restuccia2025bastion}), trusted communication units~\cite{haas2022trusted,haas2025architectural}, and target-side sockets~\cite{piccolboni2022accelerators,saha2020fpga} mediate resource access. While target-side monitors survive upstream bypasses, they treat the IP as an always-functional block behind a pass/block switch and typically store per-principal permission tables. Our design eliminates per-lease target tables and binds authorization directly to the IP's functional key.

\paragraph{Trusted Execution Environments (TEEs).} Processor and accelerator TEEs—including CURE~\cite{bahmani2021cure}, HECTOR-V~\cite{nasahl2021hectorv}, GuardNN~\cite{hua2022guardnn}, ShEF~\cite{zhao2022shef}, TNPU~\cite{lee2022tnpu}, AccShield~\cite{ren2023accshield}, confidential GPUs/NPUs~\cite{vaswani2023confidential,dhar2025guardain,peng2025secnpu,wang2024towards}, HETEE~\cite{zhu2020enabling}, and TEEM$^3$~\cite{asmussen2026teem3}—isolate workload code, data, and model weights. Functional leasing is complementary: a TEE enclave is a context (SCID) that uses our credentials to prove it holds a current lease to unlock a target IP.

\paragraph{Hardware Locking, Activation, and Provisioning.} Schemes such as SHI-Lock~\cite{haque2023shilock}, NoXLock~\cite{haque2025noxlock}, CAKE-SIP~\cite{sami2024cake}, POCA~\cite{sami2025poca}, SAFET-HI~\cite{haidar2025safet}, and SiPMeter~\cite{rahman2025sipmeter} authenticate dies or unlock packages at boot. More recently, LLA~\cite{li2026lla} embeds key-controlled permutation fabrics into systolic-array AI accelerators to lock generative models, using a pre-stored hardware key as a device-wide license. However, like earlier activation schemes, LLA leaves the key statically applied once provisioned: it cannot isolate mutually distrustful contexts sharing the same accelerator, prevent unauthorized use after an upstream filter bypass, or dynamically revoke an individual tenant's lease at runtime.

\paragraph{Memory and Capability Protection.} IOMMUs, IOPMPs~\cite{feng2024siopmp,rodriguez2023open}, NoC memory guards~\cite{porquet2011noc,fiorin2008secure}, and capability systems (CHERI~\cite{woodruff2014cheri}, Capstone~\cite{yu2023capstone}) restrict memory regions, while ECC-based memory protection~\cite{kanai2007patent} masks memory words with a process key so mismatched reads trigger ECC errors. In contrast, our enforcement point is the functionally locked IP itself: the wrapper checks a context- and epoch-bound credential on each request to reconstruct the IP's functional key.

\paragraph{Prior Uses of Deliberate ECC Errors.} Adding errors to a codeword on purpose is not new in itself: code-based encryption hides a message behind errors that only a key holder can remove~\cite{mceliece1978public}, fuzzy commitment binds a codeword to a noisy biometric witness~\cite{juels1999fuzzy}, and ECC memory protection~\cite{kanai2007patent} turns a key mismatch into a detectable ECC error. In all three, errors are something to remove or detect. \cite{veshchikov2023auth} uses deliberately introduced ECC errors (random bit flips) to detect counterfeit devices. In our design, the correctable error pattern \emph{is} the authorization evidence within the credential for a context--target--epoch lease, checked in hardware on every request to release a functional locking key.

\paragraph{Summary of the Gap.} No prior architecture combines (1) per-context, per-epoch runtime leases, (2) table-free target verification, and (3) cryptographic binding between the lease check and the IP's functional locking key.

\begin{table*}[t]
\centering
\footnotesize
\renewcommand{\arraystretch}{1.12}
\setlength{\tabcolsep}{3.5pt}

\caption{Comparison of related hardware-security mechanisms with the
proposed runtime functional-leasing architecture.}
\label{tab:functional-authorization-comparison}

\begin{tabularx}{\textwidth}{
    L{2.15cm}
    L{2.65cm}
    Y
    C{1.25cm}
    C{1.25cm}
    C{1.20cm}
    Y
}
\toprule

\textbf{Work category}
&
\textbf{Authorization or protection unit}
&
\textbf{Result of a successful security decision}
&
\textbf{Runtime multi-principal scope}
&
\textbf{Dynamic revocation}
&
\textbf{Bound to IP functionality}
&
\textbf{Protection after upstream-control bypass}
\\
\midrule

\textbf{Resource authorization and isolation}
\par
\cite{saha2020fpga,restuccia2021aker,restuccia2023framework,
nasahl2021hectorv,restuccia2025bastion,piccolboni2022accelerators,
haas2022trusted,haas2025architectural}
&
User, process, initiator, security domain, capability holder,
hardware resource, or communication endpoint
&
A transaction or operation is authorized, denied, isolated, or
admitted to the protected resource.
&
Limited; some designs
&
Some designs
&
No
&
Depends. An intact target-side monitor can reject the request despite
an upstream bypass; upstream-only checks cannot.
\\

\addlinespace[2pt]

\textbf{Trusted execution and confidential accelerators}
\par
\cite{bahmani2021cure,hua2022guardnn,zhao2022shef,lee2022tnpu,
ren2023accshield,vaswani2023confidential,dhar2025guardain,
peng2025secnpu,wang2024towards,asmussen2026teem3,zhu2020enabling}
&
Application, enclave, trusted task, accelerator workload, or
protected execution domain
&
A protected execution environment is established, and workload
code, data, model parameters, and execution state remain isolated.
&
Limited
&
Limited
&
No
&
No. Workload confidentiality or integrity may remain protected, but
authorization is generally not bound to the intrinsic functionality
of the target IP.
\\

\addlinespace[2pt]

\textbf{Conditional activation and secure provisioning}
\par
\cite{haque2023shilock,sami2024cake,sami2025poca,
haidar2025safet,rahman2025sipmeter,haque2025noxlock,li2026lla}
&
Chip, chiplet, IP instance, device identity, owner, license, or
provisioned hardware component
&
Hardware is authenticated, provisioned, unlocked, licensed,
tested, or activated.
&
No
&
Lifecycle-level
&
Yes
&
No. After chip/IP activation, the key remains statically applied to
the IP, independent of per-request access authorization.
\\

\addlinespace[2pt]

\textbf{Address-/memory-mediated protection}
\par
\cite{feng2024siopmp,rodriguez2023open,porquet2011noc,
fiorin2008secure,woodruff2014cheri,yu2023capstone}
&
Process, processor core, peripheral, accelerator, DMA engine,
address range, or memory region
&
A memory or I/O transaction is permitted, denied, restricted,
translated, or remapped.
&
Limited to protection domains
&
Mechanism-dependent
&
No
&
Depends on placement. An intact memory-side check can reject an
upstream bypass; an upstream-only check cannot.
\\

\addlinespace[2pt]

\textbf{ECC-based memory access control}
\par
\cite{kanai2007patent}
&
Matching access key for ECC-protected memory
&
Data is returned when the key matches; a mismatch is detected
as an ECC error.
&
Yes; process keys
&
No epoch protocol; key rotation
&
No; memory data
&
Yes, if the memory protection unit remains in the path.
\\

\midrule

\textbf{Proposed runtime functional leasing}
&
Security-context ID (SCID), target IP, lease policy,
and authorization epoch
&
The target-specific functional key is reconstructed and applied
only after lease verification succeeds.
&
\textbf{Yes}
&
\textbf{Yes}
&
\textbf{Yes}
&
\textbf{Yes.} Bypassing upstream filters exposes the target
interface but does not unlock the IP's intended functionality.
\\

\bottomrule
\end{tabularx}

\vspace{1pt}

\begin{minipage}{0.98\textwidth}
\scriptsize
\textit{Interpretation:}
\emph{Limited} indicates support only at a coarser granularity than a runtime context--target lease; \emph{Some designs} indicates support in a subset of architectures; \emph{Lifecycle-level} refers to device-wide reprovisioning rather than runtime per-context revocation.
\end{minipage}
\vspace{-2mm}
\end{table*}

\subsection{Background: Functional Locking and ECC}
\label{sec:background}

\paragraph{Hardware Functional Locking.} Functional locking (e.g., combinational logic locking~\cite{roy2008epic,saha2025midas} or accelerator datapath permutation locking~\cite{li2026lla}) inserts key-controlled gates, switches, or state elements into a circuit so that it computes correctly only under the locking key $LL_p$, and produces corrupted outputs under an incorrect (decoy) key. We treat any locked IP as a module with a protected key port, decoupling wrapper key release from the internal locking topology.

\paragraph{Error-Correcting Codes.} An error-correcting code (ECC) adds redundancy so a receiver can undo a limited number of bit flips, snapping a noisy word back to its original codeword, which we call its \emph{center}. Formally, a binary $[n,k,d]$ code maps $k$-bit messages to $n$-bit codewords at minimum Hamming distance $d$, correcting any error vector of weight up to $t=\lfloor(d-1)/2\rfloor$.

\subsection{Keyed ECC Neighborhoods: Intuition}
\label{sec:intuition}

We exploit the geometry of an ECC decoding ball for two simultaneous purposes: (1) we place the target IP's masked functional key at the codeword center $C$, and (2) instead of transmitting $C$ directly, the RoT intentionally flips up to $t_a$ bits of $C$ using a keyed PRF pattern $e$ computed over $(\mathrm{SCID}, p, \text{epoch}, C)$. If incidental noise $f$ has weight at most $t_f$ ($t_a+t_f\leq t$), the wrapper's decoder still recovers $C$ and the masked key (Claim~1), and verifies that the observed displacement $\widehat e = e \oplus f$ matches the PRF pattern regenerated for the caller's SCID, target, epoch, and $\widehat C$ (Claim~2).

\paragraph{Why a Lease Cannot Be Forged.} Think of the center as a public message and the flipped bits as a signature on it. Anyone holding a credential can decode both, but nobody outside the RoT and wrapper can predict \emph{which} bits must be flipped for a different caller, target, epoch, or key payload. That pattern is selected from $2^\lambda$ possibilities ($\lambda=104$ in our prototype) using a secret binding key that never leaves the RoT and wrapper—so security holds even if the IP's locking key $LL_p$ leaks:
\begin{itemize}[leftmargin=*,nosep]
    \item \emph{Copying:} Tenant~B copies Tenant~A's credential, but trusted hardware stamps B's SCID on the request, changing the expected pattern.
    \item \emph{Reuse after revocation:} Presenting last epoch's credential fails because the binding key rotates every epoch.
    \item \emph{Substitution:} Swapping the center to alter the key payload changes the center input to the PRF, changing the expected pattern.
\end{itemize}
What remains is blind guessing. The pattern neighborhoods are disjoint, so one request tests at most one pattern ($2^{-\lambda}$ success), and a hardware counter locks the bank after $Q^{\max}_{p,v}$ failures. Across $Q_{\max}=2^{24}$ total failures, forgery probability is at most $2^{24}/2^{104}=2^{-80}$ (Section~\ref{sec:ecc-construction}).
\section{System and Threat Model}        \label{sec:threat}

\paragraph{System Model.} We consider a heterogeneous SoC or multi-chiplet package where mutually distrustful contexts (e.g., VMs, processes, enclaves) share functionally locked hardware IPs. A trusted on-chip Root of Trust (RoT) maintains the lease set $\Gamma_j$---the authorized (context, target IP) pairs for epoch $j$---and holds master functional keys and epoch secrets. An external administrator sends authenticated lease updates to the RoT. The untrusted OS and hypervisor schedule contexts and store public credentials in ordinary memory, but cannot forge leases, mint credentials, or read RoT secrets.

\paragraph{Hardware Context Tagging.} Upon scheduling, trusted context-lifecycle hardware binds a unique Security Context ID, $\mathrm{SCID}_i=\langle s_i,g_i\rangle$ (slot $s_i$ and non-repeating generation $g_i$), to the active context. At request injection, trusted admission hardware at the initiator port automatically attaches the caller's $\mathrm{SCID}_i$ and the current epoch tag $v$. Software cannot spoof or modify either tag. The SCID identifies the caller but conveys no permission on its own.

\paragraph{Adversary Capabilities.} The adversary controls the untrusted software stack (OS, drivers, hypervisor) and untrusted communication fabric components (programmable firewalls, routers, or third-party transit chiplets):
\begin{itemize}[leftmargin=*,nosep]
    \item \textit{Software and Credential Attacks:} The adversary can disable or misconfigure upstream filters, inspect an IP's locked netlist, and read, copy, modify, or replay public credentials in memory (e.g., context $A$ attaching context $B$'s credential). Conservatively, the adversary may even know the static functional key $LL_p$ of one or more IPs and attempt to forge a lease for an unauthorized context.
    \item \textit{Interconnect / Bus Hardware Listener and Trojan:} A hardware listener or Trojan on the bus/NoC may snoop traffic, flip bits in the candidate credential $Y$, or drop, delay, reorder, misroute, and replay packets.
\end{itemize}

\paragraph{Trusted Endpoint Transaction Service.} To protect request metadata across the untrusted fabric, initiator admission logic and target wrappers share a lightweight authenticated transaction layer (an end-to-end MAC with per-endpoint sequence numbers and replay windows). This layer authenticates the source/target IDs, command, data, $\mathrm{SCID}_i$, epoch tag $v$, and transaction ID. Crucially, this layer \textit{does not know the lease policy}; it simply guarantees that $\langle\mathrm{SCID}_i, v\rangle$ arrives authentic and non-replayed, and that each admission causes at most one target execution. The candidate credential $Y$ is excluded from the transport MAC so ECC can correct incidental bit errors up to $t_f$ bits; corruption beyond $t_f$ bits fails wrapper verification and increments the failure counter without granting access.

\paragraph{Trusted Computing Base (TCB) and Scope.} The TCB comprises the RoT, initiator SCID/epoch admission taggers, the authenticated RoT-to-wrapper channel, and the target wrappers (including protected key wires and state sanitization for stateful IPs). We guarantee that unauthorized requests never unlock a target IP's intended function. Plaintext bus confidentiality (orthogonal via standard TEE encryption), availability under permanent packet dropping, and invasive physical/side-channel attacks inside TCB endpoints are out of scope.

\section{Functional Leasing Architecture}
\label{sec:overview}

Unlike traditional access control—which filters transactions upstream while leaving the target IP permanently unlocked—our architecture keeps shared IPs functionally locked at runtime. A request may traverse an untrusted interconnect and reach a target IP, but the target wrapper unmasks and applies the IP's correct functional key ($LL_p$) only after verifying a lease credential issued by the RoT for that specific caller ($\mathrm{SCID}_i$), target ($p$), and epoch ($j$). Figure~\ref{fig:architecture} illustrates the complete architecture, and Table~\ref{tab:overview-notation} summarizes our core notation.

\begin{table*}[t]
    \centering
    \caption{Core notation used in the architecture. Hatted quantities ($\widehat M, \widehat C, \widehat e$) are decoded or reconstructed by the target wrapper from the incoming candidate credential $Y$.}
    \label{tab:overview-notation}
    \footnotesize
    \setlength{\tabcolsep}{4pt}
    \renewcommand{\arraystretch}{1.12}
\begin{tabularx}{\textwidth}{@{}l>{\raggedright\arraybackslash}X|l>{\raggedright\arraybackslash}X@{}}
\Xhline{1.2pt}
\textbf{Symbol} & \textbf{Meaning} & \textbf{Symbol} & \textbf{Meaning} \\
\Xhline{1.2pt}
$i,p$ & Execution-context and target-IP indices. & $j,v$ & Global epoch index ($j$) and request-carried epoch tag ($v$). \\
\hline
$\mathrm{SCID}_i=\langle s_i,g_i\rangle$ & Hardware context ID (slot $s_i$, reuse generation $g_i$). & $\Gamma_j$ & Set of authorized $(\mathrm{SCID}_i, p)$ leases in epoch $j$. \\
\hline
$LL_p$ & Correct functional locking key of IP $p$; secrecy is not assumed. & $SK_j$ & Master epoch secret generated by the RoT for epoch $j$. \\
\hline
$K^{\mathrm M}_{p,j},K^{\mathrm E}_{p,j}$ & Target--epoch keys derived from $SK_j$: $K^{\mathrm M}_{p,j}$ masks $LL_p$; $K^{\mathrm E}_{p,j}$ keys the PRF for lease patterns. & $M_{p,j},C_{p,j}$ & Masked key payload ($LL_p \oplus K^{\mathrm M}_{p,j}$) and its ECC codeword center. \\
\hline
$e_{i,p,j}$ & Deliberate PRF-generated error pattern proving a lease. & $CD_{i,p,j},Y$ & RoT-issued lease credential ($C_{p,j}\oplus e_{i,p,j}$) and received candidate ($Y$). \\
\hline
$(\widehat M,\widehat C,\mathsf{ok})$ & ECC decoder outputs (message, center, success bit). & $\widehat e,e^*$ & Observed displacement ($Y\oplus \widehat C$) and wrapper-recomputed pattern. \\
\hline
$\mathcal C;\ \mathsf{Enc},\mathsf{Dec}$ & $[n,k,d]$ ECC code and its encoder/decoder. & $d_H,t_a,t_f$ & Hamming distance, deliberate pattern weight ($t_a$), and tolerated noise ($t_f$). \\
\hline
$\mathsf{KDF},\mathsf{PRF}$ & Key derivation and pseudorandom functions. & $\mathcal P,\mathsf{Pat}_K$ & Valid error-pattern set and table-free mapper from PRF output to $\mathcal P$. \\
\hline
$\mathsf{CryptoOK},\mathsf{EpochOK}, \mathsf{BudgetOK},\mathsf{Admit}$ & Wrapper verification predicates and final lease decision. & $DK_{p,v}$ & Fixed, isolated decoy key stored in wrapper bank $(p,v)$. \\
\hline
$O_{s,v},\mathrm{outstanding}_v$ & Source-local and global counts of in-flight epoch-$v$ requests. & $F_{p,v},Q^{\max}_{p,v}$ & Failed-verification counter and hardware lockout limit for bank $(p,v)$. \\
\hline
$\phi_h,\rho_h$ & Policy-snapshot cutoff for $\Gamma_h$ and deadline for epoch $h-1$ admissions. & $T_{\mathrm E},T_{\mathrm P}$ & Epoch duration ($T_{\mathrm E}$) and maximum transition propagation delay ($T_{\mathrm P}$). \\
\Xhline{1.2pt}
\end{tabularx}
\vspace{-2mm}
\end{table*}

\subsection{System Components and Request Datapath}
\label{sec:overview-path}
\label{sec:transport}

\begin{figure*}[!t]
    \centering
    \includegraphics[width=0.97\linewidth, trim={0.0cm 0.0cm 0.0cm 0cm},clip]{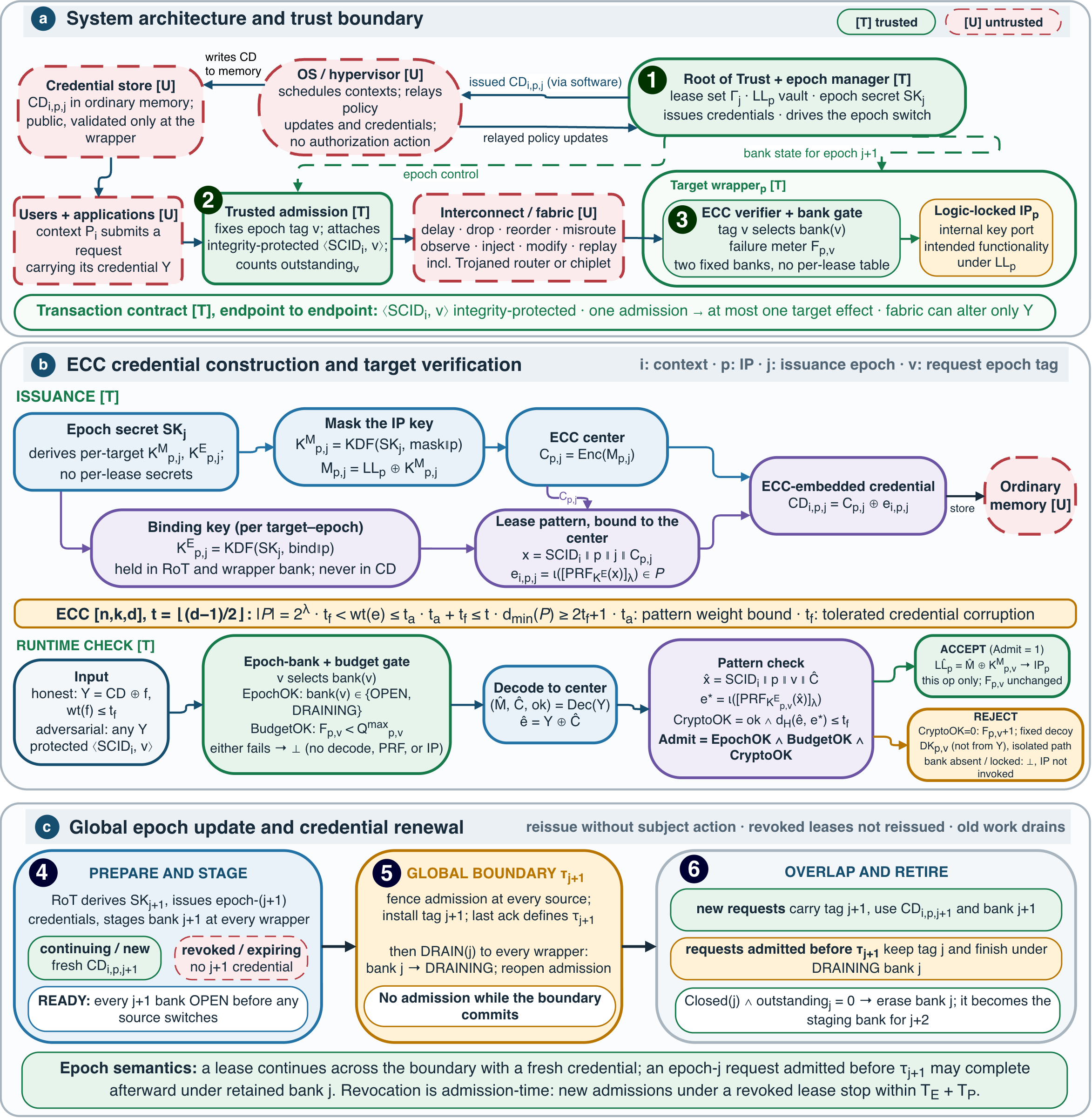}
    \caption{ECC-embedded functional leasing architecture: \textbf{(a)}~system components and trust boundary (\greencircled{1}--\greencircled{3}), \textbf{(b)}~once-per-epoch credential issuance vs. per-request wrapper verification, and \textbf{(c)}~hitless two-bank epoch renewal (\bluecircled{4}--\bluecircled{6}).
    }
    \label{fig:architecture}
\end{figure*}

\paragraph{1. Lease Provisioning at the RoT} As shown by \greencircled{1} in Figure~\ref{fig:architecture}(a), the RoT stores the functional key catalog $\{LL_p\}$ and maintains the active lease set $\Gamma_j$. Before epoch $j$ begins, the RoT generates a fresh master secret $SK_j$ and derives two target-specific keys for each IP $p$—a masking key $K^{\mathrm M}_{p,j}$ and a pattern-binding key $K^{\mathrm E}_{p,j}$—which it pushes to wrapper $p$'s staging bank over an authenticated, confidential control channel (reusing existing TEE channels where present, or establishing symmetric channels at boot; no public-key operations occur on request datapaths). Simultaneously, for each authorized pair $(\mathrm{SCID}_i, p) \in \Gamma_j$, the RoT writes a public credential $CD_{i,p,j}$ to untrusted memory.

\paragraph{2. Request Admission and Transport Contract.} When context $i$ invokes IP $p$, it attaches $CD_{i,p,j}$ to the request payload (\greencircled{2} in Figure~\ref{fig:architecture}(a)). Trusted admission hardware reads the active context register, attaches the unforgeable $\langle\mathrm{SCID}_i, v\rangle$ header, increments the source's in-flight counter $O_{s,v}$, and computes an end-to-end transport MAC over the endpoints, command/data, $\langle\mathrm{SCID}_i, v\rangle$, and a per-endpoint sequence number. Admission logic performs \textit{no permission lookup}; it only stamps the caller's identity and epoch.

\paragraph{3. Target Ingress and Local Verification.} Upon receiving a request (\greencircled{3} in Figure~\ref{fig:architecture}(a)), wrapper $p$ verifies the transport MAC and checks the sequence number against a fixed per-endpoint replay window, discarding corrupted or duplicate packets before credential verification so each admission triggers at most one target execution and one counter retirement. Next, it selects the register bank matching tag $v$ and—if the bank is active (\textsc{open} or \textsc{draining}) and below its lockout limit $Q^{\max}_{p,v}$—decodes $Y$ and verifies the lease pattern locally without contacting the RoT.

\subsection{Runtime Credential Issuance and Wrapper Verification}
\label{sec:overview-credential}
\label{sec:credential-verification}

Even if an adversary learns the IP's static key $LL_p$, lease verification remains sound because authorization depends on the secret binding key $K^{\mathrm E}_{p,j}$ held inside the wrapper bank. Figure~\ref{fig:architecture}(b) contrasts RoT issuance with per-request wrapper verification:

\paragraph{RoT Issuance (Once per Epoch).} For target $p$ in epoch $j$, the RoT derives the target--epoch keys, masks $LL_p$, and encodes the masked key into an ECC codeword center $C_{p,j}$. Then, for each leased context $\mathrm{SCID}_i$, it generates a deliberate error pattern $e_{i,p,j}$ of weight $t_a \leq t$ using a PRF keyed by $K^{\mathrm E}_{p,j}$ and XORs it onto the center:
\begin{align}
    K^{\mathrm M}_{p,j}
      &=\mathsf{KDF}(SK_j,\textsf{mask}\|p), \quad
    K^{\mathrm E}_{p,j}
       =\mathsf{KDF}(SK_j,\textsf{bind}\|p), \nonumber\\
    M_{p,j}
      &=LL_p\oplus K^{\mathrm M}_{p,j}, \quad\quad\;\;
    C_{p,j}
       =\mathsf{Enc}_{\mathcal C}(M_{p,j}), \nonumber\\
    e_{i,p,j}
      &=\mathsf{Pat}_{K^{\mathrm E}_{p,j}}
        (\mathrm{SCID}_i\|p\|j\|C_{p,j}), \nonumber\\
    CD_{i,p,j}
      &=C_{p,j}\oplus e_{i,p,j}.
    \label{eq:overview-issuance}
\end{align}
Because $K^{\mathrm M}_{p,j}$, $K^{\mathrm E}_{p,j}$, and $C_{p,j}$ depend only on $(p,j)$ and $K^{\mathrm E}_{p,j}$ is installed in wrapper $p$'s bank, the wrapper recomputes $e_{i,p,j}$ on the fly without storing any per-lease pattern table.

\paragraph{Wrapper Verification, Failure Metering, and Decoy Gating (Per Request).} Given header $\langle\mathrm{SCID}_i, v\rangle$ and candidate $Y$, wrapper $p$ checks that bank $v$ is active ($\mathsf{EpochOK}(v)=1$) and that its hardware saturating counter $F_{p,v}$ is below the lockout limit ($\mathsf{BudgetOK}_{p,v} = [F_{p,v} < Q^{\max}_{p,v}]$). It then runs its ECC decoder and PRF check:
\begin{align}
    (\widehat M,\widehat C,\mathsf{ok})
      &=\mathsf{Dec}_{\mathcal C}(Y), \nonumber\\
    \widehat e&=Y\oplus\widehat C, \nonumber\\
    e^*&=\mathsf{Pat}_{K^{\mathrm E}_{p,v}}
       (\mathrm{SCID}_i\|p\|v\|\widehat C), \nonumber\\
    \mathsf{CryptoOK}
      &=\mathsf{ok}\wedge
        [\,d_H(\widehat e,e^*)\leq t_f\,].
    \label{eq:overview-verification}
\end{align}
The wrapper increments $F_{p,v} \leftarrow F_{p,v}+1$ iff $\mathsf{EpochOK}(v) \wedge \mathsf{BudgetOK}_{p,v} \wedge \neg\mathsf{CryptoOK}$ (so valid requests never consume the failure budget). Defining $\mathsf{Admit} = \mathsf{EpochOK}(v)\wedge\mathsf{BudgetOK}_{p,v}\wedge\mathsf{CryptoOK}$ and $\mathsf{UseDecoy}_{p,v} = \mathsf{EpochOK}(v)\wedge\mathsf{BudgetOK}_{p,v}\wedge\neg\mathsf{CryptoOK}$, the wrapper drives the IP's protected key multiplexer as:
\begin{equation}
\left(K^{\mathrm{op}}_{p,v},\mathsf{Allow}\right)
  =
  \begin{cases}
    (\widehat M\oplus K^{\mathrm M}_{p,v},1),
        & \mathsf{Admit}=1,\\
    (DK_{p,v},0),
        & \mathsf{UseDecoy}_{p,v}=1,\\
    (\bot,0),
        & \text{otherwise}.
  \end{cases}
\label{eq:key-gating}
\end{equation}
When $\mathsf{Admit}=1$, the wrapper unmasks $\widehat{LL}_p = \widehat M\oplus K^{\mathrm M}_{p,v}$ and enables architectural state commits ($\mathsf{Allow}=1$). On a failed check ($\mathsf{UseDecoy}_{p,v}=1$), it never applies the candidate-derived key; instead, it either disconnects the IP ($\bot$) or applies a single, RoT-sampled fixed decoy key $DK_{p,v} \in \mathcal K_p \setminus \{LL_p\}$ with $\mathsf{Allow}=0$. A \textit{uniform rejection interface} exposes only a constant-latency rejection/decoy response without leaking $d_H(\widehat e, e^*)$ or $\mathsf{ok}$, and locks the bank once $F_{p,v} = Q^{\max}_{p,v}$.

\subsection{Hitless Two-Bank Epoch Transition and Handoff}
\label{sec:overview-renewal}
\label{sec:epoch-transition}
\label{sec:successor-preparation}
\label{sec:source-boundary}

Transitioning from epoch $j$ to $j+1$ across a distributed interconnect must avoid two hazards: (1) a \textit{validity gap}, where an initiator tags a request with $j+1$ before the target wrapper has staged epoch $j+1$ keys, and (2) \textit{premature bank erasure}, where a wrapper erases epoch-$j$ keys while a slow epoch-$j$ packet is still in flight. Each wrapper uses \textit{two physical ping-pong banks} ($\beta \in \{0,1\}$) to eliminate both hazards across three phases (Figure~\ref{fig:architecture}(c)):

\paragraph{\bluecircled{4} Policy Snapshot and Staging.} At snapshot cutoff $\phi_{j+1}$, the RoT applies queued lease additions ($\Delta^+_{j+1}$) and revocations ($\Delta^-_{j+1}$) to form $\Gamma_{j+1} = (\Gamma_j\setminus\Delta^-_{j+1}) \cup \Delta^+_{j+1}$. It samples a fresh secret $SK_{j+1}$, writes public credentials $CD_{i,p,j+1}$ to memory for continuing/new leases (issuing none for revoked leases), and pushes the derived target state into each wrapper's idle bank:
\begin{equation}
B_{p,\beta}
  =\bigl\langle
  v,\mathsf{state},
  K^{\mathrm M}_{p,v},K^{\mathrm E}_{p,v},DK_{p,v},
  F_{p,v},Q^{\max}_{p,v}
  \bigr\rangle.
\label{eq:bank-contents}
\end{equation}
Each bank cycles through $\textsc{empty}\rightarrow\textsc{staged}\rightarrow\textsc{open}\rightarrow\textsc{draining}\rightarrow\textsc{empty}$. Once wrapper $p$ authenticates the staged keys for $j+1$, it transitions that bank to \textsc{open} and returns $\textsc{ready}(p,j+1)$ to the RoT. Early opening is safe because initiator admission hardware still attaches tag $v=j$, and software cannot spoof tag $j+1$.

\paragraph{\bluecircled{5} Atomic Source Switch and Revocation Bound.} After all wrappers report \textsc{ready}, the RoT fences admission across all initiator ports $s \in \mathcal S$, switches their active tag from $j$ to $j+1$ at global boundary $\tau_{j+1}$, and sends an authenticated $\textsc{drain}(j)$ command to all wrappers (transitioning bank $j$ from \textsc{open} to \textsc{draining}) before reopening admission under $j+1$:
\begin{equation}
v(R)=
\begin{cases}
    j,   & \mathsf{adm}(R)\prec\tau_{j+1},\\
    j+1, & \tau_{j+1}\prec\mathsf{adm}(R).
\end{cases}
\label{eq:global-epoch-cut}
\end{equation}
Each initiator port enforces a hardware deadline $\rho_{j+1}$ via a local monotonic timer, closing admission if the switch to $j+1$ has not completed by $\rho_{j+1}$. With maximum snapshot interval $\phi_{h+1}-\phi_h \leq T_{\mathrm E}$ and transition propagation delay $\rho_h - \phi_h \leq T_{\mathrm P}$, any revocation stops new admissions within:
\begin{equation}
    T_{\mathrm{rev}}^{\mathrm{adm}}
       \leq T_{\mathrm E}+T_{\mathrm P}.
    \label{eq:revocation-bound}
\end{equation}
For example, with 120 active leases (7.5~KiB of 512-bit credentials per renewal), $T_{\mathrm E}=10$~s and $60$~s generate just 0.75~KiB/s and 0.125~KiB/s of credential traffic while bounding admission revocation to $10+T_{\mathrm P}$~s and $60+T_{\mathrm P}$~s; resistance to oracle-guided SAT attacks remains governed by the hardware failure budget and locking construction~\cite{subramanyan2015}.

\paragraph{\bluecircled{6} In-Flight Draining and Stateful Handoff.} Requests admitted before $\tau_{j+1}$ retain tag $j$ and finish executing via the \textsc{draining} bank while new requests use bank $j+1$. Each initiator $s$ tracks its in-flight epoch-$j$ requests via $O_{s,j}$ (decremented on authenticated completion), defining $\mathrm{outstanding}_j = \sum_{s\in\mathcal S}O_{s,j}$. Once the source switch completes ($\mathsf{Closed}(j)$) and $\mathrm{outstanding}_j = 0$, the RoT issues an authenticated erase command to zero out bank $j$ and return it to \textsc{empty} for epoch $j+2$. Thus, target wrapper storage is strictly $O(1)$ with respect to the number of contexts and leases.

For stateful, nonpartitioned IPs, wrapper $p$ also tracks $\mathsf{owner}_p = \mathrm{SCID}_i$ and an active-operation counter. When a request arrives from a different authorized SCID, the wrapper stalls dispatch until the previous owner's active operations reach zero, triggers the IP's state-clear routine, and waits for its \textsc{clean} signal before updating $\mathsf{owner}_p$. Rejected requests ($\mathsf{Allow}=0$) are blocked or restricted to a discardable decoy state that never touches $\mathsf{owner}_p$'s live registers.

\section{ECC-Embedded Credential Design and Security Analysis}     \label{sec:ecc-construction}

Because the ECC decoder is a public algorithm, anyone can decode an uncorrupted credential $CD_{i,p,j}$ to observe its codeword center $C_{p,j}$ and error displacement $e_{i,p,j}$ (and even learn $K^{\mathrm M}_{p,j}$ if $LL_p$ is known). Under the KDF key-separation assumption, however, this reveals nothing about the secret binding key $K^{\mathrm E}_{p,j}$ held in the RoT and wrapper bank. This section details how we structure the error-pattern space $\mathcal P$ to tolerate up to $t_f$ incidental bit flips while preventing credential forgery and key-payload substitution, and proves our formal security guarantees.

\subsection{Keyed ECC Neighborhoods and Table-Free Mapper}
\label{sec:keyed-neighborhood}

Let $\mathcal C$ be a binary $[n,k,d]$ linear code with correction radius $t=\lfloor(d-1)/2\rfloor$. For any $n$-bit word $Y$ within Hamming distance $t$ of a valid codeword $C=\mathsf{Enc}_{\mathcal C}(M)$, the bounded-distance decoder $\mathsf{Dec}_{\mathcal C}(Y)$ uniquely returns $(\widehat M, \widehat C, \mathsf{ok}) = (M, C, 1)$. Because an adversary can encode any arbitrary message $M'$, decoder success ($\mathsf{ok}=1$) alone does not grant access; authorization resides in the intentional displacement $e \in \mathcal P \subset \{0,1\}^n$.

To support $2^\lambda$ distinct patterns, tolerate up to $t_f$ incidental bit errors in $Y$, and keep all accepted pattern neighborhoods strictly disjoint, the pattern set $\mathcal P$ must satisfy four geometric constraints:
\begin{equation}
\begin{aligned}
    |\mathcal P| &= 2^\lambda, \qquad\qquad
    t_f < \operatorname{wt}(e) \leq t_a \quad (\forall e\in\mathcal P),\\
    t_a+t_f &\leq t, \qquad\qquad
    d_{\min}(\mathcal P)
      =\min_{e\neq e'\in\mathcal P}
        d_H(e,e')\geq 2t_f+1.
\end{aligned}
\label{eq:pattern-requirements}
\end{equation}
\begin{enumerate}[leftmargin=*,nosep]
    \item $\operatorname{wt}(e) > t_f$ ensures a bare codeword center ($\operatorname{wt}=0$) is never accepted.
    \item $t_a + t_f \leq t$ guarantees that an issued credential $Y = C_{p,j} \oplus e_{i,p,j} \oplus f$ corrupted by $\operatorname{wt}(f) \leq t_f$ bits satisfies $\operatorname{wt}(e_{i,p,j}\oplus f) \leq t$, so $\mathsf{Dec}_{\mathcal C}(Y)$ recovers $(\widehat M, \widehat C) = (M_{p,j}, C_{p,j})$ with residual distance $d_H(\widehat e, e_{i,p,j}) = \operatorname{wt}(f) \leq t_f$.
    \item $d_{\min}(\mathcal P) \geq 2t_f + 1$ ensures that the $t_f$-radius Hamming balls around distinct patterns $e, e' \in \mathcal P$ are disjoint: any candidate residual $\widehat e$ matches \textit{at most one} pattern in $\mathcal P$, preventing a single request from testing multiple patterns.
\end{enumerate}

\paragraph{Table-Free Algebraic Pattern Mapper.} Storing $2^\lambda$ patterns ($\lambda=104$) in a lookup table is infeasible. Instead, we define an algebraic bijection $\iota:\{0,1\}^{\lambda}\rightarrow\mathcal P$ mapping the $\lambda$-bit output of $\mathsf{PRF}_{K^{\mathrm E}_{p,j}}$ directly into an $n$-bit pattern:
\begin{equation}
    \mathsf{Pat}_{K}(x)=
    \iota\!\left([\mathsf{PRF}_{K}(x)]_{\lambda}\right).
    \label{eq:pattern-map}
\end{equation}
We partition $wq\leq n$ bit positions into $w$ blocks of $q=2^b$ bits and use a linear $q$-ary code $[w,r,\delta]_q$ to encode the $\lambda=br$ PRF bits into $w$ symbols $(a_1,\ldots,a_w) \in \{0,\ldots,q-1\}^w$. In each block $\ell \in \{1,\ldots,w\}$, $\iota$ sets the single bit at index $a_\ell$ to $1$ and all others to $0$ (one-hot per block). Every resulting binary pattern has exact weight $w$, and distinct patterns differ in at least $\delta$ blocks (binary Hamming distance $\geq 2\delta$). Choosing
\begin{equation}
    t_a=w>t_f,\qquad
    \delta\geq t_f+1,\qquad
    w+t_f\leq t
    \label{eq:mapper-parameters}
\end{equation}
satisfies Eq.~\eqref{eq:pattern-requirements} using compact combinational logic and zero lookup tables.

\subsection{Preventing Key-Payload Substitution}            \label{sec:payload-binding}

Why must the PRF input in Eq.~\eqref{eq:overview-issuance} include the codeword center $C_{p,j}$ alongside $\mathrm{SCID}_i\|p\|j$? If $e_{i,p,j}$ depended only on $(\mathrm{SCID}_i,p,j)$, a legitimate credential holder could decode its own credential $CD_{i,p,j}$ to isolate $e_{i,p,j} = CD_{i,p,j} \oplus C_{p,j}$, pick an arbitrary message $M'$, and submit:
\begin{equation}
    Y'=\mathsf{Enc}_{\mathcal C}(M')\oplus e_{i,p,j}.
    \label{eq:payload-substitution}
\end{equation}
The wrapper would decode $Y'$ to $\widehat M = M'$ with the identical residual $\widehat e = e_{i,p,j}$, accepting $Y'$ and driving the IP's key port with $M' \oplus K^{\mathrm M}_{p,j}$—enabling a chosen-key attack against the locked IP. Binding the PRF to $\widehat C$ turns payload substitution into an unissued-tuple forgery (Claim~2), as changing $M'$ changes $\widehat C$. (Note that a linear syndrome check $HY^T$ cannot replace full decoding because $HC^T=0$ annihilates the codeword center, leaving the syndrome blind to $M'$.)

\subsection{Security Analysis and Formal Guarantees}           \label{sec:correctness}

We state the five core security guarantees under the threat model of Section~\ref{sec:threat}. Let $\mathcal B$ be the set of active target--epoch banks over the security horizon with aggregate failure budget $Q_{\max} = \sum_{(p,v)\in\mathcal B}Q^{\max}_{p,v}$. Let $\epsilon_{\mathrm{KDF}}$ be the advantage of distinguishing the binding keys $\{K^{\mathrm E}_{p,v}\}$ from independent random keys (even if masking keys $K^{\mathrm M}_{p,v}$ leak), and $\epsilon_{\mathrm{PRF}}(N)$ be the multi-user PRF advantage over $N$ inputs. The Appendix gives detailed proofs of the claims.

\paragraph{Claim 1 (Completeness under Noise).} If $(\mathrm{SCID}_i,p)\in\Gamma_v$, bank $(p,v)$ is active with $F_{p,v}<Q^{\max}_{p,v}$, and an admitted request carries $Y = CD_{i,p,v}\oplus f$ with $\operatorname{wt}(f)\leq t_f$, the wrapper accepts ($\mathsf{Admit}=1$), reconstructs $LL_p$, and leaves $F_{p,v}$ unchanged.

\noindent\emph{Proof Sketch.} Since $\operatorname{wt}(e_{i,p,v}\oplus f) \leq t_a + t_f \leq t$, bounded-distance decoding recovers $(\widehat M, \widehat C) = (M_{p,v}, C_{p,v})$ with $d_H(\widehat e, e^*) = \operatorname{wt}(f) \leq t_f$ ($\mathsf{CryptoOK}=1$) and $\widehat M \oplus K^{\mathrm M}_{p,v} = LL_p$.

\paragraph{Claim 2 (Online Forgery Soundness).} Let $\mathcal I$ be the set of legitimately issued binding tuples $(\mathrm{SCID}_i,p,v,C_{p,v})$ across the horizon ($\vert{}\mathcal I\vert{} \leq G$). The probability that an adaptive adversary causes any wrapper to output $\mathsf{Admit}=1$ on any unissued tuple $x=(\mathrm{SCID}_i,p,v,\widehat C)\notin\mathcal I$ is bounded by:
\begin{equation}
 \Pr[\mathsf{Forge}]
 \leq
 \epsilon_{\mathrm{KDF}}
 +\epsilon_{\mathrm{PRF}}(G+Q_{\max})
 +\min\!\left\{1,\frac{Q_{\max}}{2^\lambda}\right\}.
\label{eq:forge-bound}
\end{equation}

\noindent\emph{Proof Sketch.} Replacing the KDF and PRF with random functions costs $\epsilon_{\mathrm{KDF}} + \epsilon_{\mathrm{PRF}}(G+Q_{\max})$ and makes the pattern $e^*$ for each $x \notin \mathcal I$ uniform over $\mathcal P$ ($\vert{}\mathcal P\vert{} = 2^\lambda$). Because $d_{\min}(\mathcal P) \geq 2t_f+1$ (Eq.~\eqref{eq:pattern-requirements}), any candidate residual $\widehat e$ lies within distance $t_f$ of at most one pattern in $\mathcal P$, so each failed query tests at most one pattern out of $2^\lambda$ (with no Hamming-ball volume penalty) and increments $F_{p,v}$. Capping failed checks across all banks at $Q_{\max}$ yields $Q_{\max}/2^\lambda$ by union bound, requiring $\lambda \geq \lceil\log_2(Q_{\max}/\epsilon_{\mathrm{guess}})\rceil$ for a target guessing bound $\epsilon_{\mathrm{guess}}$. This single bound rules out cross-SCID copying, cross-target replay, stale-epoch replay, and payload substitution.

\paragraph{Claim 3 (Epoch Safety and Bounded Revocation).} Every admitted request finds its matching epoch bank available until completion, and any lease revoked at time $u$ cannot admit new requests after $u + T_{\mathrm E} + T_{\mathrm P}$ except with probability $\Pr[\mathsf{Forge}]$.

\noindent\emph{Proof Sketch.} The \textsc{ready}-before-switch barrier ensures bank $j+1$ is \textsc{open} before any source attaches tag $j+1$, while the $\mathrm{outstanding}_j=0$ fence prevents erasing bank $j$ while epoch-$j$ requests remain in flight. A revocation at time $u$ enters snapshot $\phi_h \leq u + T_{\mathrm E}$ and closes epoch $h-1$ admission by $\rho_h \leq \phi_h + T_{\mathrm P}$; later requests carry $v \geq h$, forming unissued tuples subject to Claim~2.

\paragraph{Claim 4 (Fixed-Decoy Functional Enforcement).}
Let $\epsilon^{\mathrm{FD}}_{\mathrm{lock},p}(\mathbf Q_p^{\max})$ bound the probability that, without credential forgery, an unauthorized request obtains IP $p$'s intended function after observing at most $Q_{p,v}^{\max}$ fixed-decoy evaluations per bank $(p,v)$. Then the probability $\Pr[\mathsf{FunctionalBreak}_p]$ of obtaining intended functionality with or without forgery is at most:
\begin{equation}
 \Pr[\mathsf{FunctionalBreak}_p]
 \leq \Pr[\mathsf{Forge}]
 +\epsilon^{\mathrm{FD}}_{\mathrm{lock},p}
      (\mathbf Q_p^{\max}).
\label{eq:functional-bound}
\end{equation}

\noindent\emph{Proof Sketch.} Without forgery, Eq.~\eqref{eq:key-gating} either disconnects the IP ($\bot$) or applies the bank's fixed decoy $DK_{p,v}$ for at most $Q_{p,v}^{\max}$ failed checks, preventing chosen-key oracle queries; adding $\Pr[\mathsf{Forge}]$ completes the bound.

\paragraph{Claim 5 (Stateful-Target Isolation).} Under the wrapper handoff protocol, an authorized context never observes residual state from a prior context, and rejected requests cannot read or corrupt live owner state.

\noindent\emph{Proof Sketch.} Follows by induction over SCID handoffs: dispatch stalls until prior operations finish and the hardware sanitizer asserts \textsc{clean}, while $\mathsf{Allow}=0$ requests are blocked or isolated from live state.

\section{Experimental Evaluation}
\label{sec:evaluation}

We evaluate our functional leasing architecture in two stages: (1) a bit-accurate reference model to parameterize the $\mathrm{RM}$ ECC construction and verify all security decision paths, and (2) an architectural evaluation of latency, area, and system performance overhead.

\begin{table}[!htbp]
\centering
\caption{Selected $\mathrm{RM}(3,9)$ credential configuration. The final column gives the online-forgery guessing bound from Claim~2 ($Q_{\max}/2^\lambda$).}
\label{tab:selected-parameters}
\resizebox{\columnwidth}{!}{%
\begin{tabular}{@{}cccccc@{}}
\toprule
\textbf{RM $[n,k,d]$} &
\textbf{$t$} &
\textbf{$(t_a,t_f)$} &
\textbf{Pattern $[w,r,\delta]_q$} &
\textbf{$\lambda$ (bits)} &
\textbf{$Q_{\max}/2^\lambda$} \\
\midrule
$[512,130,64]$ & 31 & $(29,2)$ &
$[29,26,3]_{16}$ & 104 & $2^{-80}$ \\
\bottomrule
\end{tabular}%
}
\vspace{-2mm}
\end{table}

\subsection{ECC Parameterization and Defense Validation}
\label{sec:model-validation}

\paragraph{Code Selection.} We evaluated 39 Reed--Muller $\mathrm{RM}(r,m)$ code geometries ($5\leq m\leq10$, $1\leq r<m$). We selected $\mathrm{RM}$ because our majority-logic decoder completes in four combinational/pipelined stages, avoiding the latency of iterative Berlekamp--Massey/Chien-search $\mathrm{BCH}$ decoding. Requiring a 128-bit functional key ($k\geq128$), at least 464 pattern positions, and $t\geq t_a+t_f=31$ leaves three geometries. Of these, $\mathrm{RM}(3,9)$ ($[512,130,64]$, $t=31$) is the most compact (Table~\ref{tab:selected-parameters}).

Our table-free mapper uses a $[29, 26, 3]_{16}$ code to place a single one-hot flip in each of $w=29$ blocks of $q=16$ bits ($wq = 464 \leq 512$, leaving 48 bits unperturbed). This yields $\lambda = 26 \log_2 16 = 104$~bits, intentional weight $t_a = 29$, and minimum binary pattern distance $2\delta = 6 \geq 2t_f + 1$ (tolerating $t_f = 2$ incidental flips). Setting $Q^{\max}_{p,v} = 2^{20}$ failed attempts across 16 epoch banks ($Q_{\max} = 2^{24}$) gives an online-forgery bound of $Q_{\max}/2^\lambda = 2^{-80}$.

\paragraph{Exhaustive Noise and Attack Setting.} In our executable reference model ($\mathrm{RM}(3,9)$ majority-logic decoding, HKDF-SHA256, AES-CMAC, dual epoch banks, and failure metering), we issued credentials for 120 distinct SCIDs and confirmed 120 distinct weight-29 error patterns. Injecting all $1 + 512 + \binom{512}{2} = 131{,}329$ possible 0-, 1-, and 2-bit error masks into a valid credential yielded 100\% recovery of the codeword center and 128-bit functional key (Claim~1). Across 3,527 adversarial test vectors (payload substitution, cross-SCID copying, cross-target/stale-epoch replay, bare centers, and beyond-radius flips), $0/3{,}527$ unauthorized candidates were admitted, all routing to the fixed decoy key $DK_{p,v}$ prior to lockout. The model also exports 106 golden vectors for RTL verification.

\subsection{Architectural Performance and Synthesis}
\label{sec:arch-eval}

\paragraph{System Simulation Setup.}
We protect an AES engine in a 100~MHz VexRiscv-SMP Linux SoC built with LiteX~\cite{Kermarrec2020LiteX,LinuxOnLiteXVexRiscv} and simulated in Verilator (functional leasing is IP agnostic). The $\mathrm{RM}(3,9)$-gated AES-ECB wrapper attaches to a 32-bit Wishbone bus at uncached MMIO address \texttt{0x90000000} alongside an unprotected baseline AES peripheral. Software writes the 512-bit credential in sixteen 32-bit MMIO writes before triggering verification, then writes the AES key/input block and starts encryption. We also test the wrapper RTL standalone in Synopsys VCS to isolate hardware cycle counts. Modeling a shared Wishbone bus conservatively serializes requests that a multi-hop NoC could route concurrently, while omitting multi-hop router delay. Table~\ref{tab:arch-eval-summary} summarizes all evaluation metrics. 

\begin{table}[t]
\centering
\caption{Summary of Prototype Latency, Epoch-Exchange Overhead, and Wrapper Synthesis Results.}
\label{tab:arch-eval-summary}
\footnotesize
\setlength{\tabcolsep}{4pt}
\renewcommand{\arraystretch}{1.08}
\begin{tabularx}{\columnwidth}{@{}Yr@{}}
\toprule
\textbf{Metric / Configuration} & \textbf{Value} \\
\midrule
\multicolumn{2}{@{}l}{\textbf{Latency \& Throughput (100\,MHz System Clock)}} \\
$\mathrm{RM}(3,9)$ decode latency (standalone RTL) & 4 cycles (40\,ns) \\
Lease check, submission to key release (standalone RTL) & 101 cycles (1.01\,$\mu$s) \\
AES-only $\mid$ protected AES transaction (standalone RTL) & 22 $\mid$ 123 cycles \\
Baseline: Linux turnaround time (unprotected AES IP) & 31.92--32.59\,$\mu$s \\
Expected added turnaround time with wrapper ($\approx 3.1\%$) & $\approx 1.01$\,$\mu$s \\
\midrule
\multicolumn{2}{@{}l}{\textbf{Epoch Lease Exchange ($L = 16 \mid L = 4{,}096$ Renewals)}} \\
Credential payload per epoch ($64L$\,B) & 1\,KiB $\mid$ 256\,KiB \\
Analytical payload rate ($T_{\mathrm E} = 1$\,s) & 1\,KiB/s $\mid$ 256\,KiB/s \\
Analytical payload rate ($T_{\mathrm E} = 60$\,s) & $\approx 17$\,B/s $\mid$ 4.27\,KiB/s \\
Wishbone traffic, individual (VCS) & 1,860\,B $\mid$ 475,140\,B \\
Wishbone traffic, batched (VCS) & 1,140\,B $\mid$ 278,580\,B \\
Bus traffic reduction from batching & 38.7\% $\mid$ 41.4\% \\
Driver cycles, individual $\mid$ batched (VCS, $L=16$) & 928 $\mid$ 568 \\
Driver cycles, individual $\mid$ batched (VCS, $L=4{,}096$) & 237,568 $\mid$ 139,288 \\
\midrule
\multicolumn{2}{@{}l}{\textbf{ASAP7 7\,nm SLVT Synthesis (1\,GHz, 0.63\,V, 100\,$^\circ$C)}} \\
$\mathrm{RM}(3,9)$ decoder cell count $\mid$ area & 60,409 $\mid$ 0.0085\,$\text{mm}^2$ \\
Complete wrapper total area & 13,252.29\,$\mu\text{m}^2$ (0.0133\,$\text{mm}^2$) \\
Decoder $\mid$ Complete wrapper active power & 48.9\,mW $\mid$ 59.93\,mW \\
Energy per 4-cycle decode $\mid$ 101-cycle lease check & $\approx 0.20$\,nJ $\mid$ $\approx 6.1$\,nJ \\
\bottomrule
\end{tabularx}
\end{table}

\paragraph{Latency and Throughput.}
To evaluate latency, we built an integrated four-stage VCS benchmark connecting the $\mathrm{RM}(3,9)$ decoder, pattern mapper, two-bank CMAC wrapper, and AES workload. This testbench runs both a fully protected lease transaction and an unprotected AES-only RTL transaction for direct comparison. In this simulation, an unprotected AES-only transaction from key expansion through the final result takes 22~cycles (0.22~$\mu$s at 100~MHz). For a protected transaction, the wrapper completes the $\mathrm{RM}$ decode 4~cycles (0.04~$\mu$s) after submission, asserts lease authorization at 101~cycles (1.01~$\mu$s), and returns the final wrapped AES result after 123~cycles (1.23~$\mu$s). In Verilator Linux runs, an encryption request to the unprotected AES peripheral completes in 31.92--32.59~$\mu$s. This baseline interval covers the full software--hardware round trip: the userspace system call, MMIO register writes, polling for completion, and reading the final ciphertext. Because the wrapper transaction mirrors this software sequence, the hardware adds a deterministic penalty of 101~cycles (1.01~$\mu$s) to verify the lease prior to workload execution. Thus, functional leasing introduces an expected end-to-end latency overhead of just $\approx 3.1\%$ ($1.01/32.6$) over the baseline turnaround time a Linux application already pays to use the unprotected IP today.

\paragraph{Epoch Key and Lease Exchange Overhead.}
Renewing $L$ leases of 512~bits (64~B) each over an epoch of length $T_{\mathrm E}$ requires $R_{\mathrm{cred}}(L,T_{\mathrm E}) = 64L/T_{\mathrm E}$~B/s of credential payload. For $L=16$ and $L=4{,}096$, the payload is 1~KiB and 256~KiB per epoch—just 1~KiB/s and 256~KiB/s at $T_{\mathrm E}=1$~s, or $\approx 17$~B/s and 4.27~KiB/s at $T_{\mathrm E}=60$~s.

In a Synopsys VCS Wishbone staging simulation, each renewal writes sixteen 32-bit credential words plus a stage command, accompanied by eight header and four acknowledgment writes per renewal (individual mode) or once per batch (batched mode). Staging 16 and 4,096 renewals required 1,860~B vs. 1,140~B (38.7\% reduction) and 475,140~B vs. 278,580~B (41.4\% reduction) in individual vs. batched mode, taking 928 vs. 568 and 237,568 vs. 139,288 driver cycles (including testbench idle intervals; RoT $SK_j$ derivation and drain handshakes are outside this transfer model).

\paragraph{RTL Area, Timing, and Power.}
Table~\ref{tab:synthesis-eval} details the synthesis results using Synopsys Design Compiler with the ASAP7 7~nm SLVT library (0.63~V, 100$^\circ$C)~\cite{Clark2016ASAP7} at a 1~GHz target clock. All synthesized components close timing with non-negative slack. The complete functional leasing wrapper—comprising the $\mathrm{RM}(3,9)$ decoder ($8{,}498.49~\mu\text{m}^2$), the AES-CMAC pattern generator ($1{,}601.82~\mu\text{m}^2$, which adds CMAC subkey and tag logic around an encryption-only AES core), and the wrapper control logic and dual epoch banks ($3{,}151.98~\mu\text{m}^2$)—occupies a total of $13{,}252.29~\mu\text{m}^2$ ($0.0133~\text{mm}^2$) and consumes 59.93~mW of vectorless active power.

\begin{table}[t]
\centering
\caption{ASAP7 7\,nm Synthesis Summary (1\,GHz, 0.63\,V, 100\,$^\circ$C).}
\label{tab:synthesis-eval}
\small
\setlength{\tabcolsep}{3pt}
\begin{tabular}{@{}lrr@{}}
\toprule
\textbf{Component / Configuration} & \textbf{Area} & \textbf{Power} \\
& \textbf{($\mu\text{m}^2$)} & \textbf{(mW)} \\
\midrule
\multicolumn{3}{@{}l}{\textbf{Baseline Workload}} \\
VexRiscv CPU w/ generic cache & 35,474.42 & 107.32 \\
AES-only hardware core (enc. only) & 827.84 & 1.40 \\
\midrule
\multicolumn{3}{@{}l}{\textbf{Functional Leasing Wrapper ($O(1)$ State)}} \\
$\mathrm{RM}(3,9)$ decoder    & 8,498.49  & 48.90  \\
AES-CMAC gate (incl. AES)     & 1,601.82  & 3.40   \\
Lease wrapper logic \& banks  & 3,151.98  & 7.63   \\
\textbf{Complete Wrapper Total}& \textbf{13,252.29}& \textbf{59.93} \\
\midrule
\multicolumn{3}{@{}l}{\textbf{Traditional Table-Based Firewall ($O(L)$ State)}} \\
Firewall ($L=16$)             & 356.69    & 1.03   \\
Firewall ($L=64$)             & 1,408.22  & 4.01   \\
Firewall ($L=256$)            & 5,600.73  & 16.37  \\
\bottomrule
\end{tabular}
\end{table}

While the compact encryption-only AES core ($827.84~\mu\text{m}^2$) serves as a convenient SoC test vehicle, functional leasing is designed to amortize over larger shared accelerators (such as NPUs and multi-engine crypto blocks): the complete $0.0133~\text{mm}^2$ wrapper occupies roughly one-third the area of our minimal VexRiscv CPU core ($0.035~\text{mm}^2$), just $\sim$1.3\% of a $1~\text{mm}^2$ accelerator block, and $\sim$0.01\% of a $100~\text{mm}^2$ SoC die. Moreover, while 59.93~mW reflects continuous 1~GHz switching on every cycle, the wrapper is active only during credential verification—costing $\approx 59.93~\text{mW}\times 101~\text{ns}\approx 6.1$~nJ per 101-cycle lease check ($\approx 0.20$~nJ for the 4-cycle $\mathrm{RM}$ decode)—and can be clock-gated between requests. Crucially, because the wrapper relies on two shared epoch banks rather than per-caller state, its $O(1)$ area remains strictly constant whether the system supports 16 or 4,096 concurrent leases. As shown in Table~\ref{tab:synthesis-eval}, a traditional table-based firewall scales linearly ($O(L)$), growing roughly $16\times$ in area from $L=16$ to $L=256$; extrapolating to $L=4{,}096$ leases requires nearly $90{,}000~\mu\text{m}^2$ of firewall state, almost $7\times$ the area of our complete wrapper.

\section{Conclusion}
\label{sec:conclusion}

Upstream access-control filters alone cannot protect shared hardware IPs when a compromised hypervisor, protocol flaw, or untrusted chiplet fabric allows unauthorized requests to reach an unlocked target. This paper introduced \emph{functional leasing}, an architecture that keeps shared IPs functionally locked at runtime and releases their intended hardware behavior only when a request presents a valid, context- and epoch-bound lease credential. By embedding the target IP's masked functional key at the center of a Reed--Muller $\mathrm{RM}(3,9)$ codeword and encoding the lease proof as a keyed, correctable bit-error pattern, our target wrapper verifies permissions and unmasks the functional key locally using just two fixed-size epoch banks and zero per-lease lookup tables. Security analysis and 100~MHz LiteX/VexRiscv-SMP and ASAP7 7~nm evaluations show that functional leasing bounds online credential forgery to $2^{-80}$ while adding only 4~cycles of decoding latency and 101~cycles for the full lease check ($\approx 3.1\%$ expected turnaround overhead on a Linux AES baseline), $0.0085\text{ mm}^2$ of decoder area ($0.0133\text{ mm}^2$ for the complete wrapper), $\approx 6.1\text{ nJ}$ per full lease check at 1~GHz, and negligible epoch-renewal traffic.

\section{Acknowledgment}
\label{sec:ack}

This work was supported by the NYUAD Center for Cyber Security (CCS). Generative AI tools were used solely to assist with manuscript editing.

\bibliographystyle{ACM-Reference-Format}
\bibliography{refs}
\newpage
\section*{Appendix: Proofs of the Security Guarantees}
\label{app:security-proofs}

\begingroup
\renewcommand{\qedsymbol}{\rule{0.65em}{0.65em}}

\subsection*{Claim~1 (Completeness under Noise)}
\begin{proof}
The received word is $Y=C_{p,v}\oplus e_{i,p,v}\oplus f$. Its distance
from the issued center satisfies
\[
 d_H(Y,C_{p,v})
 =\operatorname{wt}(e_{i,p,v}\oplus f)
    \leq t_a+t_f\leq t.
\]
Bounded-distance decoding therefore returns $(\widehat M,\widehat C)=(M_{p,v},C_{p,v})$ with $\mathsf{ok}=1$. Recomputation from the protected binding input gives $e^*=e_{i,p,v}$. Since $\widehat e=Y\oplus\widehat C=e_{i,p,v}\oplus f$, we have $d_H(\widehat e,e^*)=\operatorname{wt}(f)\leq t_f$, so $\mathsf{CryptoOK}=1$. The matching active bank and the available failure budget give $\mathsf{EpochOK}(v)=1$ and
$\mathsf{BudgetOK}_{p,v}=1$ when serialized verification begins. Hence $\mathsf{Admit}=1$, and $\widehat M\oplus K^{\mathrm M}_{p,v}=LL_p$ by construction. Only failed verifications increment $F_{p,v}$, so the counter retains its previous value.
\end{proof}

\subsection*{Claim~2 (Online Forgery Soundness)}
\begin{proof}
First replace the domain-separated binding-key family with independent random keys, leaving the masking-key derivatives and permitted credential leakage available to the adversary. Then replace the binding PRFs with independent random functions, caching the output at each binding input. We stop the execution at the first forgery or at the end of the security horizon, whichever comes first.

At most $G$ distinct issued inputs occur, including those used in successful or failed evaluations of a previously issued tuple. Every evaluation at an unissued input before the first forgery fails and atomically increments $F_{p,v}$. A terminal successful test can begin only while $F_{p,v}<Q^{\max}_{p,v}$, so its bank has incurred at most $Q^{\max}_{p,v}-1$ earlier failures. Thus each logical target--epoch bank contributes at most $Q^{\max}_{p,v}$ unissued-input tests, including the successful test if present. Summing over banks gives at most $Q_{\max}$ such tests. The hybrids therefore cost at most
\[
    \epsilon_{\mathrm{KDF}}+\epsilon_{\mathrm{PRF}}(G+Q_{\max}).
\]

Because $\iota$ is a bijection, the expected pattern $E_x$ for each unissued binding input $x$ is now uniform over $\mathcal P$ and independent of the random-function outputs at other inputs. A candidate with reconstructed residual $\widehat e$ can test at most one such pattern. Indeed, two distinct patterns within distance $t_f$ of $\widehat e$ would be within distance $2t_f$ of each other by the triangle inequality, contradicting $d_{\min}(\mathcal P)\geq 2t_f+1$.

To handle adaptive choices, fix the adversary's coins, the random-function values on issued inputs, and the remaining randomness independent of the unissued patterns, including the decoy choices. Run a hypothetical execution in which every test of an unissued input returns the ordinary rejection response and consumes one failure-budget entry. Tests of issued inputs follow the real verification rule. For a fixed bank, command, and data, the uniform rejection interface makes both the response and its latency independent of the expected pattern. The hypothetical transcript is therefore independent of every $E_x$ at an unissued input.

Let $T$ contain the distinct pairs $(x,e)$ tested at unissued inputs in that transcript. The budget and the minimum pattern distance give $|T|\leq Q_{\max}$. The real and hypothetical executions agree up to the response to the first successful unissued test. Consequently, a real forgery implies $E_x=e$ for some $(x,e)\in T$. Each equality has probability $1/|\mathcal P|=2^{-\lambda}$. A union bound followed by averaging over the fixed choices gives
\[
    \Pr[\mathsf{Forge}\mid\mathsf{RF}]
    \leq \min\!\left\{1,\frac{Q_{\max}}{2^\lambda}\right\},
\]
where $\mathsf{RF}$ denotes the random-function hybrid. Adding the two hybrid costs gives the bound in Claim~2.

The same argument covers decoder miscorrection. A request with $\mathsf{ok}=0$ fails verification. If a word decodes with $\mathsf{ok}=1$ to an unintended $\widehat C$, that center becomes part of $x=(\mathrm{SCID}_i,p,v,\widehat C)$. Whenever the resulting tuple lies outside $\mathcal I$, the test is included in the same budget, regardless of which tuple the submitted credential came from.
\end{proof}

\subsection*{Claim~3 (Epoch Safety and Bounded Revocation)}
\begin{proof}
Before release, each request tagged $j$ increments exactly one trusted source counter $O_{s,j}$. Its contribution to $\mathrm{outstanding}_j=\sum_s O_{s,j}$ persists until authenticated completion settles the target effect. If the transport supports cancellation, an abort acknowledgment may retire the request only after target ingress has stopped any in-progress effect and prevented execution of a delayed copy. The replay window discards a canceled identifier within the window, and the sequence-number check discards older copies. A source timeout alone leaves the counter unchanged. The transport therefore permits at most one target execution per admission, and $\mathrm{outstanding}_j=0$ implies that no admitted epoch-$j$ request can later affect the target.

Every successor bank is \textsc{open} before trusted admission can attach tag $j+1$. The protected tag selects its matching bank throughout the request's lifetime. The epoch manager erases bank $j$ only after $\mathsf{Closed}(j)$ rules out new epoch-$j$ admissions and $\mathrm{outstanding}_j=0$ accounts for all earlier ones. These two conditions keep the old bank available through completion, including while it is \textsc{draining}. A permanently dropped request without authenticated completion or safe cancellation keeps the bank pinned.

Let $\phi_h$ be the first snapshot cutoff at or after the revocation time $u$. Since consecutive cutoffs are at most $T_{\mathrm E}$ apart, $0\leq\phi_h-u\leq T_{\mathrm E}$. Let $\rho_h$ be the latest source cutoff for the preceding epoch. The propagation bound, including source-timer skew, gives $0\leq\rho_h-\phi_h\leq T_{\mathrm P}$. Therefore
\[
    \rho_h-u=(\rho_h-\phi_h)+(\phi_h-u)
    \leq T_{\mathrm E}+T_{\mathrm P}.
\]
By $\rho_h$, each source has switched to the successor epoch or fenced admission. Epoch identifiers are never reused within the security horizon. While the pair remains revoked, the RoT issues it no credential for any epoch $v\geq h$. A newly released request from that pair thus presents an unissued binding tuple, and wrapper acceptance is a forgery covered by Claim~2. Requests admitted before the cutoff may still complete through their draining bank.
\end{proof}

\subsection*{Claim~4 (Fixed-Decoy Functional Enforcement)}
\begin{proof}
If the wrapper admits an unauthorized request, the event is included in $\mathsf{Forge}$. If the epoch has no matching active bank or the bank is failure-locked, the key multiplexer selects $\bot$, and the IP is disconnected. Otherwise, a credential failure atomically increments $F_{p,v}$ with $\mathsf{Allow}=0$. A wrapper that exposes a decoy response evaluates the submitted command and data under the fixed $DK_{p,v}$ in the isolated rejection path. Every candidate taking this path in the same bank selects that same key. The response commits no architectural state.

Each externally visible decoy evaluation consumes one failure-budget entry. Thus bank $(p,v)$ exposes at most $Q^{\max}_{p,v}$ evaluations. To bound a break in the absence of forgery, run the adversary in the joint fixed-decoy experiment for target $p$. The simulator samples the epoch secrets, derives the binding and masking keys, issues credentials, and runs the wrapper's verification logic. Until a forgery occurs, every admitted request has an issued input, so the simulator can answer it using its oracle for the intended functionality under $LL_p$. It forwards each visible decoy evaluation to the corresponding bank's decoy interface and handles a disconnected request locally.

This simulation reproduces the wrapper transcript on executions without forgery. The experiment permits adaptive choices of commands and data across epochs, all auxiliary information allowed by the threat model (including $LL_p$ if known), and unrestricted queries to the intended-functionality oracle. The vector $\mathbf Q^{\max}_p$ bounds decoy queries separately for each epoch. Hence any exposure through the rejection path, including a functionally equivalent decoy, is counted by the experiment, giving
\[
    \Pr[\mathsf{FunctionalBreak}_p\wedge\neg\mathsf{Forge}]
    \leq \epsilon^{\mathrm{FD}}_{\mathrm{lock},p}(\mathbf Q^{\max}_p).
\]
The complementary event $\mathsf{FunctionalBreak}_p\wedge\mathsf{Forge}$ has probability at most $\Pr[\mathsf{Forge}]$. Adding the two contributions proves Claim~4.
\end{proof}

\subsection*{Claim~5 (Stateful-Target Isolation)}
\begin{proof}
Induct on owner handoffs. At initialization, the wrapper assigns the first owner only after preexisting security-visible target state has been cleared. The wrapper dispatches an admitted operation against live state only when its SCID equals the protected owner SCID. Dispatch under the same owner therefore preserves the invariant that security-visible live state belongs to that owner.

On an owner change, the wrapper blocks new dispatch, waits until every old-owner operation is terminal, invokes the sanitizer, and receives \textsc{clean} before changing the owner. Quiescence prevents a late old-owner write, and sanitization clears retained state before the first new-owner operation can read it. The invariant therefore holds after the handoff.

For a request with $\mathsf{Allow}=0$, the wrapper either blocks IP invocation or uses only the isolated, discardable decoy context. That context has no read or write path to live owner state and leaves no persistent state. Inserting a rejection at any point therefore preserves the invariant. Induction establishes isolation through the protected target interface under the stated mediation and sanitization assumptions.
\end{proof}

\endgroup

\end{document}